\documentclass[letterpaper,twocolumn]{article}
\usepackage[T1]{fontenc}
\usepackage[utf8]{inputenc}

\usepackage{geometry}
\usepackage{setspace}
\usepackage[labelformat=simple]{subcaption}
\usepackage{url} 
\usepackage{amsmath,lipsum}
\usepackage{hyperref}
\usepackage{cleveref}
\usepackage{graphicx}
\usepackage{esint} 
\usepackage{accents} 
\usepackage{cuted}
\usepackage{widetext}
\usepackage{float}
\usepackage{graphicx}
\usepackage{dcolumn}
\usepackage{bbm}
\usepackage{bm}
\hypersetup{colorlinks=true,citecolor=blue,urlcolor=blue,linkcolor=blue}
\usepackage{xcolor}
\usepackage{microtype}  
\usepackage{lmodern}
\usepackage{afterpage}
\usepackage{dblfloatfix}

\usepackage{upgreek}
\usepackage{siunitx}
\usepackage{titlesec}

\usepackage{caption}
\titlespacing*{\section}{0pt}{3ex}{1ex}
\usepackage[style = chem-acs, articletitle=true,maxbibnames=99]{biblatex}
\usepackage{xpatch}

\xpatchbibdriver{inproceedings}
{\usebibmacro{byauthor}\setunit{\addspace}\usebibmacro{in:}}
{\usebibmacro{byauthor}\setunit{\addperiod\space}\usebibmacro{title}\setunit{\addperiod\space}\usebibmacro{in:}}
{}
{\PackageWarning{biblatex-chem}{Failed to patch inproceedings driver}}
\DeclareFieldFormat[inproceedings]{volume}{#1}

\usepackage{graphicx}
\usepackage{float}
\newfloat{scheme}{htbp}{los}
\floatname{scheme}{Scheme}
\floatname{chart}{Chart}
\newfloat{graph}{htbp}{loh}

\usepackage{chemformula} 
\usepackage[version = 4]{mhchem} 

\usepackage{authblk}
\author[1,\#]{Delong Feng}
\author[1,2,\#]{Shupei Lin}
\author[1]{Jianwei Tang}
\author[1,*]{Xue-Wen Chen}

\affil[1]{School of Physics, Institute for Quantum Science and Engineering, Hubei Fundamental Research Center for Physics, and Hubei Key Laboratory of Gravitation and Quantum Physics, Huazhong University of Science and Technology, Luoyu Road 1037, Wuhan, 430074, People’s Republic of China}
\affil[2]{College of Science, Shantou University, Shantou 515063, People’s Republic of China}

\affil[$\#$]{These authors contributed equally to this work.}

\title{Incoherent Dark-Field Direct Sensing of Large-Range Two-Dimensional Transverse Displacement with Subnanometer Precision}
\date{*Email: xuewen\textunderscore chen@hust.edu.cn}

\begin{document}

\twocolumn[
\maketitle

\begin{abstract}
	Precise, wide-range transverse-displacement measurement underpins applications in microscopy, semiconductor manufacturing, quantum technologies, and materials science. Most existing optical approaches measure displacement indirectly through fabricated markers or structured illumination, limiting their applicability. Existing direct approaches impose stringent requirements on illumination and system stability, limiting their measurement range and hindering their use in practice. Here, we demonstrate direct dark-field sensing of large-range two-dimensional transverse displacement with subnanometer precision. We leverage dark-field microscopy with incoherent Köhler uniform illumination, and show subnanometer-scale random surface undulations generate spatially unique scattering patterns that are temporally stable and robust against illumination perturbations. Using a single initial dark-field image as the reference, we directly retrieve displacements spanning three orders of magnitude without intermediate references or cumulative tracking. On a polished silicon wafer, we demonstrate precisions of 0.27, 0.28, 0.46, and 0.74 nm over displacements of 10 nm, 200 nm, 2 \textmu m, and 10 \textmu m, respectively.  These results establish intrinsic surface roughness with dark-field imaging as a readily available metrological resource for robust, large-range, high-precision displacement sensing without artificial markers. 
\end{abstract}

\section*{Keywords}
transverse displacement measurement, incoherent Dark-Field imaging, optical sensing, intrinsic surface roughness



\vspace{2\baselineskip}
]

\begin{figure*}[t]
	\centering
	\includegraphics[width=155mm]{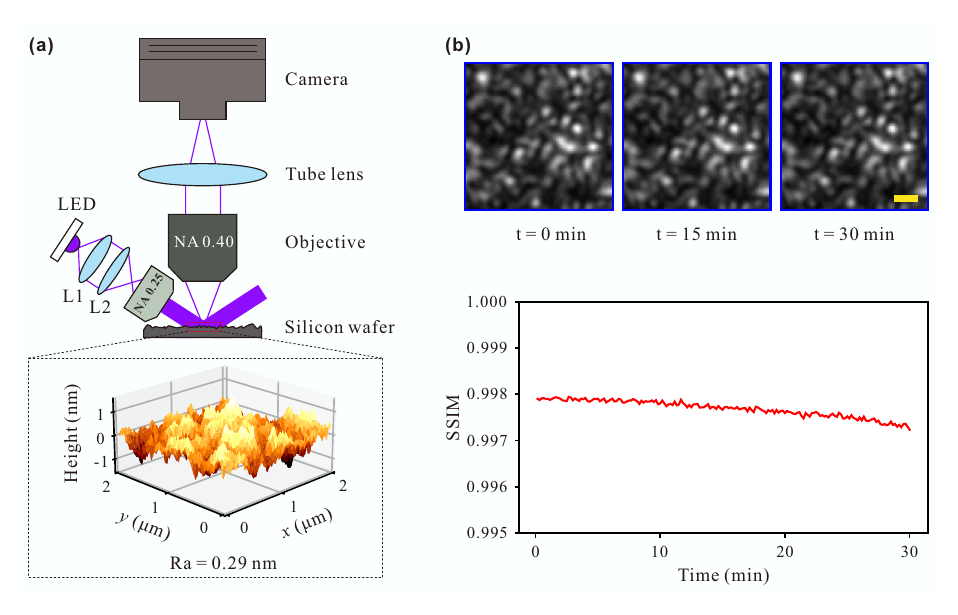}
	\caption{Dark-field imaging over a polished silicon wafer surface produces a stable scattering pattern. (a) Schematic of the experimental setup and an AFM image of the wafer surface morphology. L1 and L2 represent two lenses. (b) Top: Dark-field scattering image patterns (scale bar: 2 \textmu m) of the same wafer area captured at different times. The bottom panel shows the evolution of the structural similarity index measure (SSIM) over time, indicating temporal stability. }
	\label{Fig1}
\end{figure*}
\section{Introduction}

Precise measurement of transverse displacement (TD) over a wide range is essential to fields as diverse as microscopy\cite{RN22,RN88,RN25,RN90}, semiconductor manufacturing\cite{RN111,RN95}, quantum technologies\cite{RN83,RN96}, nanophotonic device assembly\cite{RN66}, and materials science\cite{RN97}. For example, high-fidelity super-resolution microscopy requires real-time drift correction, advanced semiconductor manufacturing demands stringent overlay accuracy, and the assembly of nanophotonic systems relies on precise positioning of functional structures. Meeting these diverse needs calls for measurement techniques that ideally combine high precision, a wide measurement range, and stability while minimally perturbing the measurement target.

Over the past decades, a variety of optical techniques have been developed for high-precision TD measurement. Most of these techniques follow two broad strategies. The first uses artificial micro- or nanostructures on the target as markers or spatial references, including lithographic alignment marks\cite{RN98}, nanoparticle markers\cite{RN113,RN109,RN100}, micrometalens arrays\cite{RN49}, optical nanoantennas\cite{RN112,RN114,RN101,RN116,RN117,RN102,RN121,RN122,RN103}, metasurfaces\cite{RN47,RN9,RN11,RN104,RN86,RN105,RN80,RN87} and liquid-crystal micro/nano-structures\cite{RN32,RN106}. The second exploits interactions between nanostructures and structured light, such as those featuring optical singularities\cite{RN107,RN10}, photonic spin skyrmions\cite{RN38}, and superoscillations\cite{RN120,RN33}, to encode displacement into measurable optical responses. These approaches have not only shown intriguing physics but also successfully demonstrated nanometer or even subnanometer precisions. However, they require micro- or nanostructures to be fabricated on or attached to the target, potentially introducing contamination, modifying the surface, or reducing the usable area. Moreover, the measured displacement is specific to the locations of these structures and may not represent motion elsewhere on the target when for instance thermal expansion or strain gives rise to spatially nonuniform displacement. Methods based on structured light can also be limited by the spatial extent and temporal stability of the optical field. However, this approach relies on a dedicated scattering element and provides a relatively limited direct measurement range. These limitations motivate direct displacement measurements using optical references intrinsic to the target.

Recently, a direct approach leveraging the intrinsic surface roughness of substrates was demonstrated for marker-free TD measurement with subnanometer precision\cite{RN27}. This approach relies on interference between the scattering of the subnanometer-scale surface undulations and a reference beam. The ubiquity of these undulations, combined with the high sensitivity of interferometric scattering (iSCAT) microscopy\cite{RN118,RN119,RN108,RN123}, makes this approach attractive. However, this iSCAT-based approach requires extremely stable optical system as well as uniform, and coherent illumination on the surface, limiting the high-precision TD measurement range to approximately 100 nm. The stringent requirements also hinder their use in practice.

Here, we introduce an incoherent dark-field direct approach that combines subnanometer precision with a wide measurement range and robustness to fluctuations in illumination conditions. We leverage dark-field optical microscopy with incoherent Köhler illumination, and show that light scattered by the intrinsic surface undulations forms a spatially unique and temporally stable image pattern that translates with the substrate. We demonstrate subnanometer measurement precision for TDs ranging from ten nanometers to more than ten micrometers, establishing intrinsic surface roughness with dark-field imaging as a natural optical reference for precise displacement sensing over a wide range.

\begin{figure}[!t]
	\centering
	\includegraphics{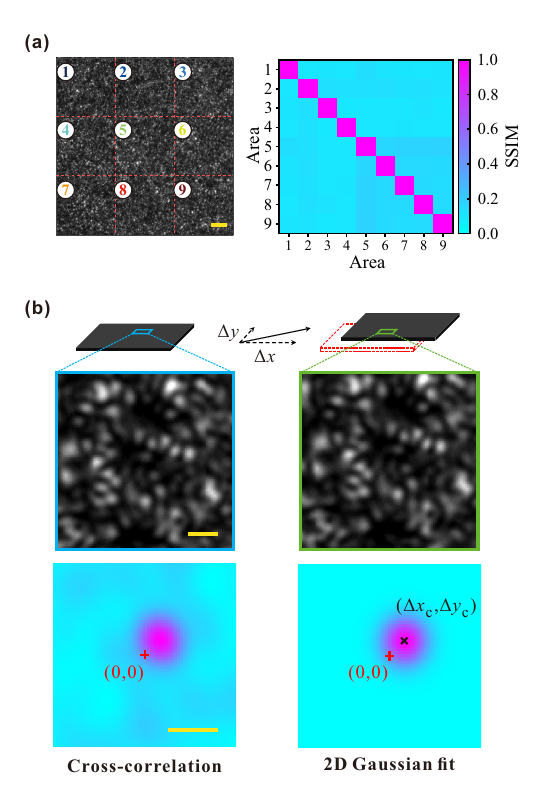}
	\caption{Principle of marker-free transverse displacement sensing. (a) Dark-field scattering patterns of nine different areas (left) and their mutual SSIMs (right). (b) Dark-field scattering patterns of a specific wafer area before (upper left) and after (upper right) the wafer movement. Lower left: Calculated cross-correlation between the scattering patterns before and after the movement as a function of assumed lateral displacements. Lower right: two-dimensional (2D) Gaussian fit of the cross-correlation. Scale bars: 10 \textmu m (a, left), 2 \textmu m (b, upper panel), and 1 \textmu m (b, lower panel).}
	\label{Fig2}
\end{figure}

\section{Results and discussion}
\subsection{Surface roughness as optical reference}

Figure 1(a) shows the schematic of the experimental setup for sensing large-range two-dimensional (2D) TD of a silicon wafer. The wafer surface is polished, featuring an arithmetical mean roughness of only 0.29 nm as displayed by the height map obtained via atomic force microscopy (AFM). We illuminate the wafer surface using a light-emitting diode with a Köhler configuration\cite{RN64}. The light source emits at 420 nm with a spectral bandwidth of 14 nm, and delivers an irradiance of about 7.6 mW/mm\textsuperscript{2} over the wafer surface at an oblique angle of 62°. The scattered light from the wafer surface is collected through an objective with a numerical aperture (NA) of 0.4, and sent through a tube lens to the camera for imaging. Figure 1(b) depicts three dark-field images for a surface area of about 12 \textmu m×12 \textmu m at three different times. We observe that such a random pattern is temporally stable and translates laterally with the wafer, indicating that it could be perceived as an optical fingerprint of a specific region of the wafer surface, which is analogous to the speckle patterns observed with iSCAT microscopy\cite{RN27} or other methods such as coherent laser light with an integration sphere\cite{RN26}. As the wafer surface is clean according to our AFM measurements, here the pronounced random pattern is formed through direct scattering of the subnanometer-scale surface undulations under incoherent illumination. Thus, it will allow large-range measurement and is robust against setup and illumination instabilities as well as small sample tilting. 

To evaluate the temporal stability of the dark-field scattering pattern, we continuously recorded images over a period of 30 min at 10-second intervals, yielding a total of 180 images. Representative images acquired at t = 0, 15 min, and 30 min are shown in Figure 1(b). To quantify the similarity between two patterns $I_1$ and $I_2$, we adopt the structural similarity index measure (SSIM) defined as

\begin{equation}
	{\rm{SSIM(}}{I_1},{I_2}{\rm{)}} = \frac{{{\mathop{\rm cov}} ({I_1},{I_2})}}{{\sigma ({I_1})\sigma ({I_2})}}
	\label{Eq1}
\end{equation}
where $\upsigma(I_1)$ and $\upsigma(I_2)$ denote the standard deviations of intensities in image $I_1$ and image $I_2$, respectively. cov($I_1$, $I_2$) represents their covariance. The lower panel of Figure 1(b) plots the SSIM($I_0$, $I_t$), namely, the similarity between dark-field image $I_0$(at t = 0) and the image acquired at time t. The SSIM remains consistently above 99.7\% throughout the entire 30-min observation period, demonstrating the excellent temporal stability of the dark-field pattern.

Our Köhler illumination configuration provides spatially uniform illumination over a millimeter-scale field of view. Consequently, when the wafer undergoes a TD, the entire dark-field pattern translates together with the wafer while preserving its spatial distribution. We further find that the pattern is highly robust against fluctuations in the illumination conditions. Specifically, we perturb the illumination by changing the incidence angle by 1 mrad, translating the illumination beam by 80 µm, and varying the illumination power by 5\%. In all cases, the SSIMs between the dark-field patterns recorded before and after the perturbation remain above 99.6\%. Detailed experimental procedures and results are provided in the Supplementary Material. These measurements demonstrate that the combination of incoherent Köhler illumination and dark-field detection substantially relaxes the stability requirements imposed on the illumination system. 

Having established the temporal stability of the dark-field pattern, we next examine its spatial uniqueness across different regions of the wafer, which is essential for using the pattern as an intrinsic optical fingerprint of the surface. We select a region of 108 \textmu m×108 \textmu m and divide it into a 3×3 array of subregions, as shown in Figure 2(a), yielding nine dark-field patterns. Although all nine images are acquired simultaneously under identical experimental conditions, their spatial distributions are markedly different. This difference arises from the random, spatially uncorrelated subnanometer-scale surface undulations in different regions of the wafer. We calculate the pairwise SSIM between the nine patterns, with the resulting similarity matrix shown on the right of Figure 2(a). While each pattern is, by definition, perfectly correlated with itself, the SSIM between any two distinct regions is below 0.17, indicating negligible spatial correlation. Taken together, the high temporal stability and spatial uniqueness establish the dark-field scattering pattern as an intrinsic optical fingerprint of the wafer surface, providing a natural reference for high-precision transverse-displacement measurements.

\subsection{Principle of 2D transverse displacement sensing}

We next illustrate the principle of displacement retrieval in Figure 2(b). When the wafer undergoes a TD, the entire dark-field pattern translates accordingly. To quantitatively determine this displacement, we define a cross-correlation function XC($\Delta x$, $\Delta y$) between the dark-field image patterns before ($I_1(x,y)$) and after ($I_2(x,y)$) the displacement as

\begin{equation}
	{\rm{XC}}(\Delta x,\Delta y) = \frac{{\sum\limits_{x,y} {\left[ {{{\rm{I}}_1}(x,y) - {{{\rm{\bar I}}}_1}} \right]\left[ {{{\rm{I}}_2}(x + \Delta x,y + \Delta y) - {{{\rm{\bar I}}}_2}} \right]} }}{{\sqrt {\sum\limits_{x,y} {{{\left[ {{{\rm{I}}_1}(x,y) - {{{\rm{\bar I}}}_1}} \right]}^2}\sum\limits_{x,y} {{{\left[ {{{\rm{I}}_2}(x,y) - {{{\rm{\bar I}}}_2}} \right]}^2}} } } }}
	\label{Eq2}
\end{equation}

where $\Delta x$ and $\Delta y$ are the assumed displacements in x and y directions, respectively. $\bar{I}_1$ and $\bar{I}_2$ are the mean intensities of $I_1(x,y)$ and $I_2(x,y)$, respectively. To obtain a well-defined cross-correlation peak, we use dark-field patterns acquired over a surface area of 36 \textmu m×36 \textmu m, which contains approximately 3150 diffraction-limited resolution areas in our imaging system. The resulting cross-correlation map exhibits a single, well-localized peak, as shown in the lower-left panel of Figure 2(b). We determine the peak position by fitting the correlation map with a two-dimensional Gaussian function. The fitted center, ($\Delta x_c$, $\Delta y_c$), directly yields the TD of the wafer along the two orthogonal directions. Analogous to localization in super-resolution microscopy\cite{RN22,RN88}, the precision with which the correlation-peak center can be determined can substantially exceed both the width of the correlation peak and the camera pixel size.

\begin{figure*}[]
	\centering
	\includegraphics{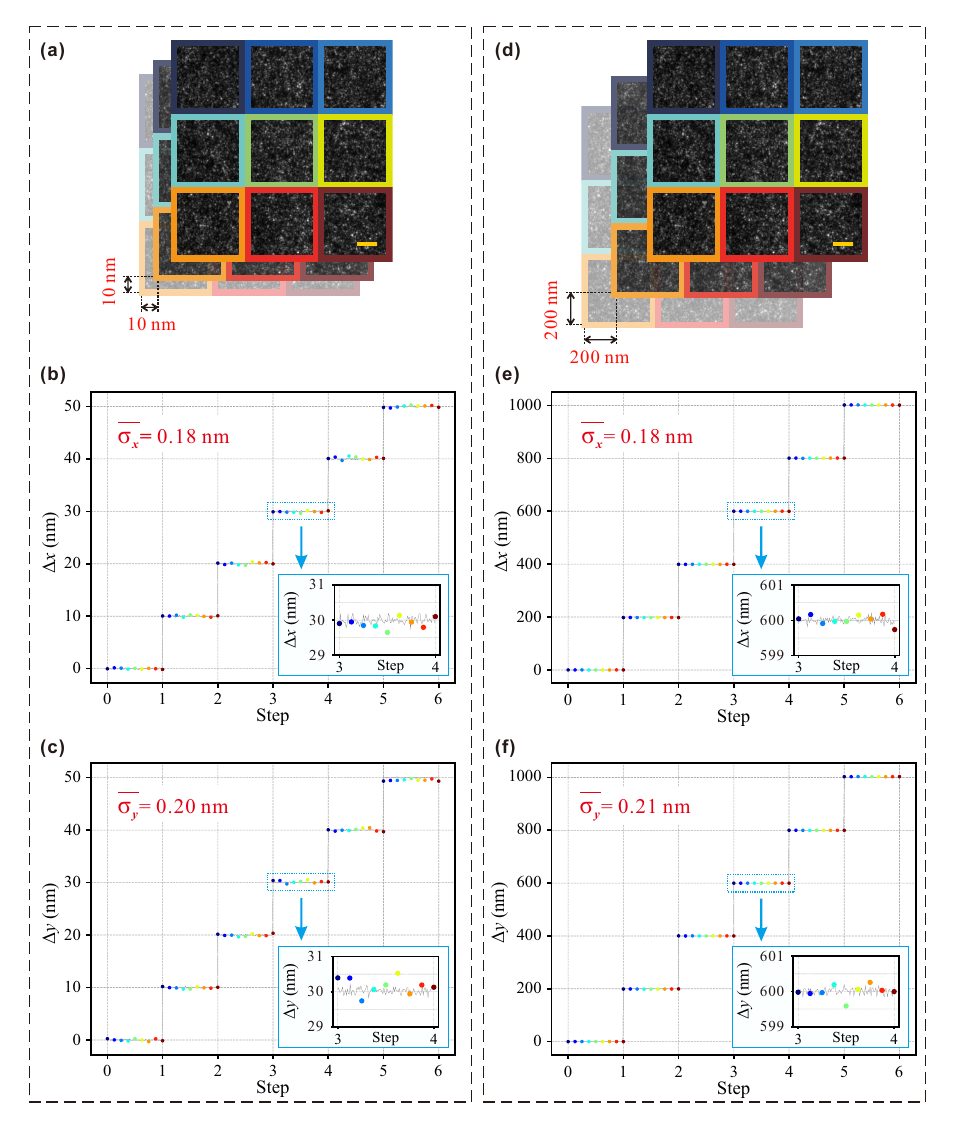}
	\caption{Experimental demonstration of marker-free transverse displacement sensing and the reproducibility. (a) Schematics of the dark-field scattering pattern movements for transverse displacements with 10-nm steps in x and y directions simultaneously.  Measured transverse displacement values along the x (b) and y (c) directions obtained from nine color-coded scattering patterns for a series of 5 steps. The gray traces are the readouts from piezoelectric nanopositioners. (d), (e) and (f) are the same as (a), (b) and (c) but for movement steps of 200 nm.  In (b), (c), (e), and (f), $\overline{\sigma_x}$ and $\overline{\sigma_y}$ are the averages of these standard deviations across the five steps. The scale bars in (a) and (d) are 10 \textmu m.}
	\label{Fig3}
\end{figure*}

\begin{figure*}[]
	\centering
	\includegraphics{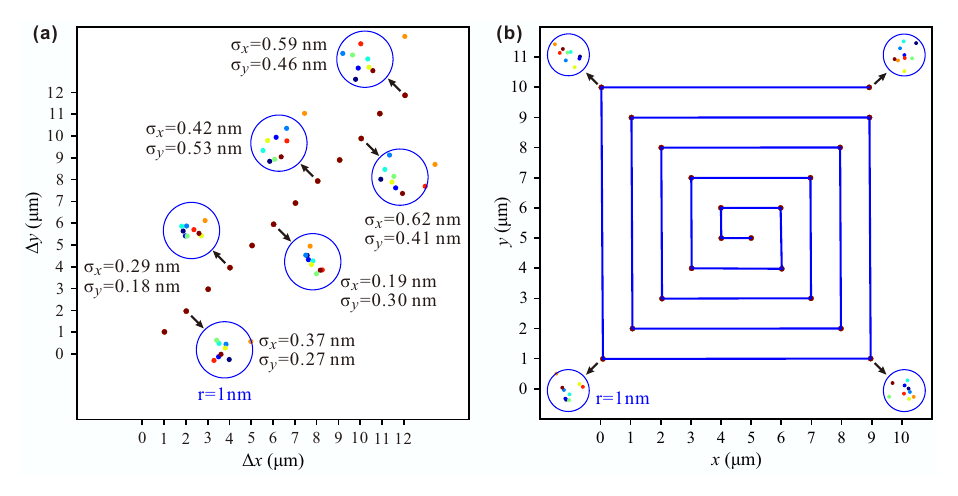}
	\caption{Marker-free tracking of large transverse movements. (a) Measured transverse displacements with varied steps starting from 1 \textmu m to 12 \textmu m in both x and y directions. (b) Measured step-wise in-plane trajectory of the wafer. The color-coded dots are the measured results obtained independently from nine different areas.}
	\label{Fig4}
\end{figure*}

\subsection{Demonstration of small/medium-step displacement sensing}

We next experimentally demonstrate marker-free, high-precision, large-range two-dimensional TD sensing using these intrinsic dark-field patterns. We first investigate relatively small displacements, with step sizes ranging from tens to hundreds of nanometers along both the x and y directions. To provide an independent reference for comparison, the experimental setup is made to be highly stable and the wafer movement is only actuated by a closed-loop piezoelectric nanopositioner, whose electronic readouts can serve as the benchmark for the optically retrieved displacements. The wafer is mounted without externally applied mechanical stress, and the ambient temperature is kept constant during the measurement time to minimize deformations.

As indicated by the colored boxes in Figs. 3(a) and 3(d), we use nine independent dark-field patterns, each covering an area of 36 \textmu m×36 \textmu m, to retrieve the TD. Over the imaged field of view, the wafer motion can be treated as a rigid-body translation, such that all nine subregions undergo the same displacement. Because the nine dark-field patterns are acquired simultaneously within a single camera frame, they provide nine independent estimates of the same displacement. Moreover, the subregions contain mutually uncorrelated intrinsic surface fingerprints. The consistency among the independently retrieved displacements therefore provides a direct measure of the reproducibility of the measurement. Owing to the weak dark-field scattering signal, an exposure time of 1 s is used for each image acquired with a commonly used industrial CMOS camera. It is worth noting that the acquisition time could be substantially reduced by increasing the illumination intensity and using a better camera.

We first use the nanopositioner to generate displacement steps of 10 and 200 nm along both transverse directions, as illustrated in Figure 3(a) and 3(d), respectively. For 10-nm steps along both the x and y directions simultaneously, the measured results are presented in Figure 3(b) and 3(c). At each displacement step, the nine color-coded data points represent the values independently retrieved from the nine dark-field patterns indicated in Figure 3(a). The gray curve shows the electronic position readout of the closed-loop nanopositioner over a 10-s interval, and the inset provides an enlarged view of one representative measurement. The displacements independently retrieved from all nine dark-field patterns show good agreement with the mean electronic readout of the nanopositioner. Across all five 10-nm-step measurements, the averaged 2D standard deviation is 0.27 nm, with $\upsigma _x$ = 0.18 nm and $\upsigma _y$ = 0.20 nm, respectively. Additional data are presented in the Supplementary Material. We then increase the displacement step size to 200 nm, with the corresponding results shown in Figure 3(e) and 3(f). Comparable performance is obtained, with the nine independently measured displacements again exhibiting close agreement with one another and with the nanopositioner readout. Across all five 200-nm-step measurements, the averaged 2D standard deviation is 0.28 nm, with $\upsigma _x$ = 0.18 nm and $\upsigma _y$ = 0.21 nm, respectively. This subnanometer precision originates from the high temporal stability and strong spatial uniqueness of the dark-field patterns generated by the random subnanometer-scale surface undulations. Importantly, the agreement among the nine independent measurements demonstrates that the achieved precision is not specific to a particular local region of the wafer.

\subsection{Demonstration of direct large-step displacement sensing}

We next extend the measurements to substantially larger TDs. Figure 4(a) shows the optically measured displacements along both the x and y directions for programmed step sizes ranging from 1 \textmu m to 12 \textmu m. The inset presents enlarged views of the measurements at step sizes of 2, 4, 6, 8, 10, and 12 \textmu m. For each displacement, the simultaneously retrieved values from the independent dark-field patterns are clustered within the blue circles of 1-nm radius. The corresponding standard deviations are summarized in Figure 4(a). For the step with $\Delta x$ = $\Delta y$ = 2 \textmu m, the combined standard deviation of the measured values is 0.46 nm, with $\upsigma _x$ = 0.37 nm and $\upsigma _y$ = 0.27 nm, respectively. For the step with $\Delta x$ = $\Delta y$ = 10 \textmu m, the combined standard deviation of the measured values is 0.74 nm, with $\upsigma _x$ = 0.62 nm and $\upsigma _y$ = 0.41 nm, respectively. Notably, these measurements directly resolve a single TD exceeding 10 \textmu m with subnanometer precision, reaching relative uncertainty below $1.0 \times 10^{-4}$, without requiring markers or intermediate position references. This combination of large measurement range and subnanometer precision further enables the tracking of arbitrary two-dimensional lateral motion of the wafer. Figure 4(b) shows an example in which the wafer is programmed to follow a two-dimensional spiral trajectory using the nanopositioner. The trajectory is faithfully reconstructed by the dark-field-pattern-based displacement measurement. The enlarged view in the inset shows that the simultaneously retrieved positions remain confined within circles of 1-nm radius, further demonstrating subnanometer-scale measurement precision throughout the two-dimensional motion.

\section{Conclusion}
In summary, we have demonstrated a robust direct method based on incoherent dark-field imaging for large-range two-dimensional transversedisplacement sensing. Under incoherent Köhler illumination and dark-field detection, the intrinsic subnanometer-scale surface variations generate spatially unique scattering patterns over a large area that are highly stable in time and translate with the substrate. This combination of temporal stability and spatial uniqueness allows different surface regions to serve as independent displacement references and enables reproducible subnanometer-precision measurements of TDs. Using a single initial dark-field image as the reference, TDs from the 10-nm scale to beyond 10 \textmu m can be directly retrieved without artificial markers, intermediate position references, or cumulative tracking. The measurements also remain robust against representative perturbations of the illumination angle, beam position, and optical power, demonstrating that the combination of incoherent Köhler illumination and dark-field detection substantially relaxes the stability requirements on the illumination system. 

Using dark-field microscopy with uniform Köhler illumination, large areas (millimeter scale) of the wafer surface undulations, conventionally regarded as an undesirable source of optical scattering or imaging noise, can now be recorded as useful unique spatial image patterns. Because such patterns are intrinsically and continuously distributed across the substrate, the method be implemented at arbitrary positions within the accessible field of view. Thus, the continuous distribution of independent optical fingerprints naturally enables spatially resolved displacement sensing over an extended area for a target. Tracking multiple local regions could extend the method from rigid-body translation to deformation, strain, and spatially varying drift measurements. This capability may be useful for wafer positioning and overlay metrology, precision-stage calibration, drift correction, and deformation characterization. More broadly, by turning ubiquitous surface roughness from an optical nuisance into a metrological resource, this work establishes a simple, non-invasive route to high-precision displacement sensing without artificial markers.

\section*{Acknowledgements}

The authors acknowledge financial support from the National Natural Science Foundation of China (12525414, 62235006, 62405106), State Key Laboratory of Precision Measurement Technology and Instruments (2024PMTI05), the China Postdoctoral Science Foundation (2024T170295, GZC20230887), the Fundamental Research Funds for the Central Universities (2023BR003).

\section*{Supporting information}

The following files are available free of charge.

\begin{itemize}
  \item Supporting information: this document provides experimental setup details and characterization data supporting the conclusions in the main text.
\end{itemize}

\printbibliography

\end{document}